\pdfoutput=1
\documentclass[11pt,a4paper]{article}
\usepackage[utf8]{inputenc}
\usepackage[T1]{fontenc}
\usepackage[margin=1in]{geometry}
\usepackage{amsmath,amssymb,amsthm,mathtools,booktabs,microtype}
\usepackage{tikz,pgfplots}
\pgfplotsset{compat=1.18}
\usepackage{hyperref}
\hypersetup{hypertexnames=false,colorlinks=true,linkcolor=blue!60!black,citecolor=blue!60!black,urlcolor=blue!60!black,pdftitle={Symmetry-Free Partial-Trace Obstructions to Two-Local Quantum Permutation Gates},pdfauthor={Ivan Kurganskiy}}

\theoremstyle{plain}
\newtheorem{theorem}{Theorem}[section]

\newtheorem{proposition}[theorem]{Proposition}

\DeclareMathOperator{\Tr}{Tr}
\DeclareMathOperator{\Herm}{Herm}
\DeclareMathOperator{\Span}{span}
\DeclareMathOperator{\diag}{diag}
\DeclareMathOperator{\Spec}{Spec}
\DeclareMathOperator{\rank}{rank}
\DeclareMathOperator{\ord}{ord}
\DeclareMathOperator{\im}{im}
\DeclareMathOperator{\SWAP}{SWAP}
\DeclareMathOperator{\lcm}{lcm}

\title{\textbf{Symmetry-Free Partial-Trace Obstructions to Two-Local Quantum Permutation Gates}}
\author{Ivan Kurganskiy\thanks{Independent Researcher. ORCID 0009-0005-6084-0225. Email \texttt{mcv.bear@gmail.com}.}}
\date{}
\begin{document}
\maketitle
\begin{abstract}
Although time-independent two-body Hamiltonians synthesize every multiqudit wire-permutation involution ($\ord(\pi) = 2$) directly via commuting disjoint $\SWAP$ interactions---as well as the three-qubit Toffoli and Fredkin gates---without conservation-law restrictions, whether higher-order multiqudit wire permutations $P_\pi$ ($\pi \in S_n$, order $L = \ord(\pi) \ge 3$, local dimension $d \ge 2$) admit ancilla-free single-pulse $2$-local generators $P_\pi = e^{-i\alpha} e^{-iH}$ ($H \in \mathcal{H}_{\le 2}$) has remained open. Because every two-site partial trace $\Tr_{[n]\setminus S}(P_\sigma)$ ($|S| \le 2$) is invariant under $\sigma \leftrightarrow \sigma^{-1}$, any exact $2$-local generator satisfies the necessary condition $2r\, m_r(\pi, d)/L \in \mathbb{Z}$ for all $1 \le r < L$, and any nonzero fractional defect enforces an explicit operator-norm error floor across all $2$-local Hamiltonians with $\|H\|_{\mathrm{op}} \le E$. Evaluating the spectral multiplicities $m_r$ of the $n$-qudit cyclic shift $P_n$ via Ramanujan sums excludes $2$-local qubit realizations for all $n = 2^a$ ($a \ge 2$) and all $3 \le n \le 1092$ via generalized base-$2$ Wieferich congruences, leaves only Mirimanoff primes $p = 11, 1{,}006{,}003, \dots$ unexcluded among odd prime lengths on qutrits, and motivates a $320$-bit interval Krawczyk certificate for an exact $2$-local four-qutrit shift generator $H_* = (\pi/2) X_*$ with real algebraic coupling coefficients after normalization by $\pi/2$.
\end{abstract}

\section[Introduction]{\raggedright Introduction}\label{sec:intro}

Routing quantum information across limited-connectivity processors and executing $\mathrm{SU}(d)$-equivariant permutational subroutines~\cite{Zheng2025PRA} require implementing multi-site wire permutations $P_\pi$ ($\pi \in S_n$). In digital circuit architectures, compiling long-range permutations relies on SWAP-routing networks, combinatorial or algebraic circuit compression, or mid-circuit measurement feedback~\cite{Barenco1995,Beals2013ProcRSoc,DiMatteo2016QST,Childs2019TQC,Cirstoiu2020npj,Kokcu2022PRA,Peng2022PRA,Ashhab2022PRA,Ashhab2024PRA,Baumer2024PRXQ}. An alternative analog paradigm synthesizes target multiqudit unitaries directly at unit evolution time $t = 1$ ($\hbar = 1$) under a single stationary (time-independent) $k$-local Hermitian Hamiltonian~\cite{Christandl2004PRL,Albanese2004PRL,Kay2010IJQI,Banchi2016npj,Innocenti2020,Lewis2025PRA,Wiedmann2026JPhysA,NelsonBarnes2026PRA}:
\begin{equation}\label{eq:strob-perm}
P_\pi \;=\; e^{-i\alpha} e^{-iH}, \qquad H \in \mathcal{H}_{\le k}\bigl((\mathbb{C}^d)^{\otimes n}\bigr), \quad \alpha \in \mathbb{R},
\end{equation}
across $d$-level encodings and native qudit registers ($d \ge 2$)~\cite{Sawaya2020,Wang2020Qudits,Ringbauer2022NatPhys}. Throughout, we write $[n] := \{1, \dots, n\}$ and define the geometry-free (all-to-all) $k$-local Hermitian subspace
\begin{equation}\label{eq:h-lek-def}
\mathcal{H}_{\le k}\bigl((\mathbb{C}^d)^{\otimes n}\bigr) \;:=\; \Span_{\mathbb{R}}\Bigl\{h_S \otimes I_{[n]\setminus S} \;:\; S \subseteq [n],\; |S| \le k,\; h_S \in \Herm\bigl((\mathbb{C}^d)^{\otimes |S|}\bigr)\Bigr\},
\end{equation}
imposing neither spatial lattice-adjacency constraints nor symmetry conservation laws on $H$. The \emph{minimal ancilla-free stationary locality} of a unitary $U \in U\bigl((\mathbb{C}^d)^{\otimes n}\bigr)$ is defined as
\begin{equation}\label{eq:min-loc-def}
\ell(U) \;:=\; \min\Bigl\{k \in \{0, 1, \dots, n\} \;:\; \exists\, H \in \mathcal{H}_{\le k}\bigl((\mathbb{C}^d)^{\otimes n}\bigr),\; \alpha \in \mathbb{R}\text{ such that } e^{-iH} = e^{i\alpha} U\Bigr\},
\end{equation}
which satisfies $\ell(P_\pi) \ge 2$ for every nontrivial permutation $\pi \in S_n \setminus \{\mathrm{id}\}$.

Existing no-go theorems obstruct local generation of global unitaries only under additional symmetry or geometric hypotheses. When continuous $U(1)$ or $\mathrm{SU}(d)$ conservation laws are imposed on $H$, sector-determinant invariants forbid $(n-1)$-local realizations of global controlled-phase gates~\cite{Marvian2022,Marvian2024}. On spatially one-dimensional lattices with finite-range or power-law-decaying interactions, the Gross--Nesme--Vogts--Werner index of quantum cellular automata~\cite{Gross2012CMP}, its converse Lieb--Robinson extension~\cite{Ranard2022AHP}, and Frobenius light-cone bounds~\cite{YinLucasStephen2024PRA} forbid short-time generation of the $1$D shift unitary uniformly across all local dimensions $d \ge 2$. Once both conservation laws and spatial geometry constraints are lifted (allowing arbitrary couplings on the complete interaction graph $K_n$), none of these obstructions applies: pre-engineered $1$D spin chains implement $n$-qubit spatial mirror state transfer up to an excitation-number-dependent phase~\cite[Eqs.~(11)--(13)]{Albanese2004PRL}, every wire-permutation involution $\tau \in S_n \setminus \{\mathrm{id}\}$ ($\ord(\tau) = 2$, including phase-exact $n$-qudit mirror reversal) is synthesized directly on $K_n$ in a single stationary $2$-local pulse via commuting disjoint $\SWAP$ interactions (Section~\ref{sec:trace}), Banchi, Pancotti, and Bose~\cite{Banchi2016npj} demonstrated unmodulated $2$-local Toffoli synthesis using auxiliary link qubits, and Innocenti \emph{et al.}~\cite{Innocenti2020} demonstrated that both the three-qubit Toffoli gate and the three-qubit Fredkin (controlled-SWAP) transposition admit ancilla-free $2$-local stationary generators directly on three qubits (while multi-pulse global interactions compile Clifford and multiply-controlled gates at constant pulse count~\cite{Bravyi2022}, and Riemannian geodesic algorithms search numerically for time-independent $2$-local generators~\cite{Lewis2025PRA}).

Because every wire-permutation involution $\tau \in S_n \setminus \{\mathrm{id}\}$ ($L = 2$, including two-site exchange $\SWAP_{1,2} = \frac{1}{2}(I_4 + X_1 X_2 + Y_1 Y_2 + Z_1 Z_2)$ and phase-exact $n$-qudit mirror reversal) and the three-qubit Fredkin gate~\cite{Innocenti2020} have order two, a fundamental analytical question arises for single-pulse analog gate design and Floquet engineering~\cite{Eckardt2017}: \emph{can higher-order wire permutations $P_\pi$ ($L = \ord(\pi) \ge 3$)---and specifically the $n$-qudit cyclic shift $P_n|x_1,\dots,x_n\rangle = |x_n,x_1,\dots,x_{n-1}\rangle$---be synthesized without ancillas in a single stationary pulse by some symmetry-free all-to-all $2$-local Hamiltonian $H \in \mathcal{H}_{\le 2}$?} Because $\Spec(P_n)$ consists of $n$-th roots of unity with exponentially large multiplicities $\Theta(d^n/n)$, continuous unitary freedom in choosing the matrix logarithm $\log(P_n)$ inside degenerate eigenspaces~\cite{Higham2008} introduces $\Theta(d^{2n}/n)$ internal parameters, defeating unique-logarithm $2$-local projection and non-degenerate spectral arguments.

In this paper, we address this question by deriving a general symmetry-free partial-trace necessary condition, proving its perturbation stability at bounded generator norm, and constructively resolving the four-site qubit-to-qutrit cyclic-shift transition (while leaving remaining necessary-sieve survivors open):
\begin{enumerate}
    \item \emph{Symmetry-free partial-trace necessary condition and bounded-energy error floor (Section~\ref{sec:trace}, Theorem~\ref{thm:perm-trace} and Proposition~\ref{prop:approx-floor}):} Because every two-site partial trace $\Tr_{[n]\setminus S}(P_\sigma)$ ($|S| \le 2$) is invariant under $\sigma \leftrightarrow \sigma^{-1}$, any exact ancilla-free $2$-local generator of $P_\pi$ ($L = \ord(\pi)$) must satisfy the arithmetic sieve $\frac{2 r\, m_r(\pi, d)}{L} \in \mathbb{Z}$ for all $1 \le r < L$. Whenever the fractional defect $\delta_{\mathrm{pt}}(\pi, d) := \max_{1 \le r < L}\operatorname{dist}(\frac{2r m_r}{L}, \mathbb{Z})$ is nonzero, unitary spectral-cluster separation and normal eigenprojector perturbation~\cite{DavisKahan1970,Bhatia1997} enforce a strictly positive operator-norm error floor across all $2$-local Hamiltonians of bounded norm $\|H\|_{\mathrm{op}} \le E$ (complementing continuous Lie-group representation error bounds~\cite{vanLuijk2024JPhysA}; Fig.~\ref{fig:energy-floor}(a)).
    \item \emph{Qubit power-of-two exclusion and Wieferich--Mirimanoff laws (Section~\ref{sec:wieferich}, Theorem~\ref{thm:wieferich}):} Evaluating $m_r(P_n, d)$ via Ramanujan sums~\cite{Ramanujan1918} excludes $2$-local cyclic shifts on qubits ($d = 2$) for all powers of two $n = 2^a$ ($a \ge 2$) and every integer $3 \le n \le 1092$: passing the necessary partial-trace condition is equivalent to the generalized base-$2$ Wieferich congruence $2^{p_i - 1} \equiv 1 \pmod{p_i^{a_i + 1}}$~\cite{Wieferich1909,Crandall1997,Dorais2011}. On qutrits ($d = 3$), odd prime lengths pass this necessary condition if and only if $p$ is a Mirimanoff prime ($p = 11, 1{,}006{,}003, \dots$~\cite{Mirimanoff1910,Kloss1965JRNBS}), whereas every odd local dimension $d$ passes the partial-trace condition at $n = 4$ (Fig.~\ref{fig:energy-floor}(b)).
    \item \emph{Multi-pulse SWAP bypass and certified four-qutrit $2$-local realization (Section~\ref{sec:qutrit}, Proposition~\ref{prop:bypasses} and Theorem~\ref{thm:qutrit4-sharp}):} While two $2$-local dihedral SWAP pulses synthesize any $P_n$ ($n \ge 3$) with uncentered norm sum $(n-1)\pi$ or phase-centered norm sum $\frac{n-1}{2}\pi$, at the smallest-dimension cyclic-shift survivor $(n, d) = (4, 3)$ ($D = 81$) a dual-verified $320$-bit interval Krawczyk contraction certificate~\cite{Krawczyk1969,Rump2010Acta} establishes an exact single-pulse ancilla-free $2$-local generator $H_* = (\pi/2) X_*$ with real algebraic coupling coefficients after normalization by $\pi/2$ ($e^{-iH_*} = P_{(1234)}$), demonstrating sharpness of the $n = 4$ qubit-to-qutrit ($d = 2 \to 3$) transition.
\end{enumerate}

\section[Symmetry-Free Partial-Trace Necessary Condition and Bounded-Energy Error Floor]{\raggedright Symmetry-Free Partial-Trace Necessary Condition and Bounded-Energy Error Floor}\label{sec:trace}

Let $\pi \in S_n$ ($n \ge 2$) have order $L = \ord(\pi) \ge 2$, and let $P_\pi \in U((\mathbb{C}^d)^{\otimes n})$ ($d \ge 2$) permute tensor factors via $P_\pi|x_1,\dots,x_n\rangle = |x_{\pi^{-1}(1)},\dots,x_{\pi^{-1}(n)}\rangle$. Writing $c(\sigma)$ for the number of disjoint cycles of $\sigma \in S_n$ (including fixed points, so $\Tr(P_\sigma) = d^{c(\sigma)}$), discrete Fourier projection gives the multiplicity of $e^{2\pi i r/L}$ in $\Spec(P_\pi)$:
\begin{equation}\label{eq:mult-fourier}
m_r(\pi, d) \;=\; \frac{1}{L}\sum_{t=0}^{L-1} e^{-2\pi i r t / L}\, d^{c(\pi^t)} \;\in\; \mathbb{Z}_{\ge 0} \quad (0 \le r < L).
\end{equation}

\begin{theorem}[Symmetry-Free $2$-Local Partial-Trace Necessary Condition]\label{thm:perm-trace}
Let $\pi \in S_n$ ($n \ge 2$, $L = \ord(\pi) \ge 2$) and $d \ge 2$. If there exist a $2$-local Hermitian Hamiltonian $H \in \mathcal{H}_{\le 2}((\mathbb{C}^d)^{\otimes n})$ (with no symmetry or graph-locality assumptions on $H$) and $\alpha \in \mathbb{R}$ such that $e^{-iH} = e^{i\alpha} P_\pi$, then
\begin{equation}\label{eq:trace-int}
\frac{2 r\, m_r(\pi, d)}{L} \;\in\; \mathbb{Z} \qquad \forall r \in \{1, 2, \dots, L - 1\}.
\end{equation}
If the defect $\delta_{\mathrm{pt}}(\pi, d) := \max_{1 \le r < L}\operatorname{dist}\bigl(\frac{2r m_r(\pi,d)}{L},\, \mathbb{Z}\bigr)$ is strictly positive, the ancilla-free stationary locality satisfies $\ell(P_\pi) \ge 3$.
\end{theorem}

\begin{proof}
Fix any $\sigma \in S_n$ and any two-site subset $S = \{u, v\} \subseteq [n]$ ($u \neq v$). If $u, v$ lie in distinct cycles of $\sigma$, contracting tensor indices outside $S$ yields $\Tr_{[n]\setminus S}(P_\sigma) = d^{c(\sigma)-2} I_{d^2}$; if $u, v$ lie in the same cycle of $\sigma$, contracting along the two directed cycle arcs $u \to \dots \to v$ and $v \to \dots \to u$ yields $\Tr_{[n]\setminus S}(P_\sigma) = d^{c(\sigma)-1}\SWAP_{u,v}$. Taking one further partial trace covers $|S| \le 1$. Because $\sigma^{-1}$ induces the exact same disjoint-cycle partition as $\sigma$ and $\SWAP_{u,v}$ is symmetric, $\Tr_{[n]\setminus S}(P_\sigma - P_{\sigma^{-1}}) = 0$ for every $|S| \le 2$, whence $\Tr\bigl((P_\pi^t - P_\pi^{-t}) H\bigr) = 0$ for every $H \in \mathcal{H}_{\le 2}$ and $t \in \mathbb{Z}$. Let $P_\pi = \sum_{s=0}^{L-1} e^{2\pi i s/L} \Pi_s$ ($\rank\Pi_s = m_s$). Since $P_\pi$ is real orthogonal in the computational basis, $\overline{\Pi_r} = \Pi_{L-r}$ and $m_{L-r} = m_r$ for all $1 \le r < L$. If $e^{-iH} = e^{i\alpha} P_\pi$, then $H$ preserves each eigenspace $\im(\Pi_s)$ with eigenvalues $-\alpha - \frac{2\pi s}{L} + 2\pi k_{s,j}$ ($k_{s,j} \in \mathbb{Z}$, $1 \le j \le m_s$). Writing $K_s := \sum_{j=1}^{m_s} k_{s,j} \in \mathbb{Z}$, summing over $1 \le j \le m_r$ cancels $-m_r\alpha$ in $\Tr((\Pi_{L-r} - \Pi_r) H) = 2\pi\bigl(\frac{2r m_r}{L} - m_r + K_{L-r} - K_r\bigr)$. By Fourier inversion, $\Pi_{L-r} - \Pi_r = \frac{i}{L}\sum_{t=1}^{L-1}\sin(\frac{2\pi r t}{L})(P_\pi^t - P_\pi^{-t})$ is trace-orthogonal to $\mathcal{H}_{\le 2}$, forcing $\Tr((\Pi_{L-r} - \Pi_r) H) = 0$ and Eq.~\eqref{eq:trace-int}.
\end{proof}

We refer to the necessary condition~\eqref{eq:trace-int} as the \emph{partial-trace arithmetic sieve}, and call a pair $(\pi, d)$ with $\delta_{\mathrm{pt}}(\pi, d) = 0$ an \emph{unexcluded sieve survivor}. Every nontrivial wire-permutation involution $\tau \in S_n \setminus \{\mathrm{id}\}$ ($L = 2$) satisfies $\frac{2\cdot 1\cdot m_1}{2} = m_1 \in \mathbb{Z}$ automatically and admits an exact phase-free $2$-local realization ($\ell(P_\tau) = 2$) for every $d \ge 2$: factoring $\tau = (u_1, v_1)\cdots(u_m, v_m)$ into $m \in \{1, \dots, \lfloor n/2\rfloor\}$ pairwise disjoint transpositions, the operators $\SWAP_{u_s, v_s} \in \mathcal{H}_{\le 2}((\mathbb{C}^d)^{\otimes n})$ act on disjoint tensor-factor pairs, pairwise commute, and satisfy $\SWAP_{u_s, v_s}^2 = I$, so the single stationary $2$-local generator $H_\tau := \frac{\pi}{2}\sum_{s=1}^m (I - \SWAP_{u_s, v_s}) \in \mathcal{H}_{\le 2}((\mathbb{C}^d)^{\otimes n})$ yields $e^{-i H_\tau} = \prod_{s=1}^m e^{-i\frac{\pi}{2}(I - \SWAP_{u_s, v_s})} = \prod_{s=1}^m \SWAP_{u_s, v_s} = P_\tau$ directly (whereas $1$D nearest-neighbor spin-chain mirror transfer~\cite[Eqs.~(11)--(13)]{Albanese2004PRL} introduces an excitation-number-dependent phase; see also the three-qubit Fredkin transposition~\cite{Innocenti2020}). For $L \ge 3$, by contrast, Theorem~\ref{thm:perm-trace} establishes necessity of Eq.~\eqref{eq:trace-int} without establishing sufficiency: while $(n, d) = (4, 3)$ is constructively certified in Theorem~\ref{thm:qutrit4-sharp}, whether any unexcluded sieve survivor ($\delta_{\mathrm{pt}}(\pi, d) = 0$) is obstructed by higher spectral moments remains open, so general insufficiency of Eq.~\eqref{eq:trace-int} is not proved here.

In analog gate synthesis, physical implementations tolerate a small nonzero gate error $\varepsilon = \|e^{-iH} - e^{i\alpha} P_\pi\|_{\mathrm{op}}$ under a bounded generator norm $\|H\|_{\mathrm{op}} \le E$. Perturbation stability of spectral cluster traces shows that Theorem~\ref{thm:perm-trace} cannot be bypassed by approximate bounded-norm $2$-local synthesis:

\begin{proposition}[Quantitative Bounded-Energy Approximate Synthesis Error Floor]\label{prop:approx-floor}
Suppose $\pi \in S_n$ ($L = \ord(\pi) \ge 3$) satisfies $\delta_r := \operatorname{dist}\bigl(\frac{2r m_r(\pi,d)}{L},\, \mathbb{Z}\bigr) > 0$ for some $1 \le r < L$. Then for every $E \ge 0$, every $2$-local Hermitian Hamiltonian $H \in \mathcal{H}_{\le 2}((\mathbb{C}^d)^{\otimes n})$ with $\|H\|_{\mathrm{op}} \le E$, and every global phase $\alpha \in \mathbb{R}$,
\begin{equation}\label{eq:approx-floor}
\bigl\|e^{-iH} - e^{i\alpha} P_\pi\bigr\|_{\mathrm{op}} \;\ge\; \min\!\left\{\sin\!\left(\frac{\pi}{L}\right),\; \frac{2\pi\,\delta_r\,\sin(\pi/L)}{4 m_r E + \frac{2\pi}{3} m_r \sin(\pi/L)}\right\} \;>\; 0.
\end{equation}
\end{proposition}

\begin{proof}
Note first that $\delta_r > 0$ implies $r \neq L/2$ and $m_r \ge 1$. Let $U := e^{-iH}$, $V := e^{i\alpha} P_\pi$, and $\varepsilon := \|U - V\|_{\mathrm{op}}$. If $\varepsilon \ge \sin(\pi/L)$, Eq.~\eqref{eq:approx-floor} holds automatically; assume $\varepsilon < \sin(\pi/L)$. Adjacent distinct eigenvalues $\nu_s := e^{i(\alpha + 2\pi s/L)}$ of the unitary $V$ have chord separation $2\sin(\pi/L) > 2\varepsilon$. Along the linear interpolation $V(t) := (1-t)V + t U$ ($t \in [0,1]$), every point $\zeta$ on the circle $\Gamma_s := \{\zeta \in \mathbb{C} : |\zeta - \nu_s| = \sin(\pi/L)\}$ satisfies $\|(\zeta I - V)^{-1}\|_{\mathrm{op}} = 1/\sin(\pi/L) < 1/\varepsilon \le 1/\|V(t) - V\|_{\mathrm{op}}$, so the Riesz projector $P_s(t) := \frac{1}{2\pi i}\oint_{\Gamma_s}(\zeta I - V(t))^{-1}\,d\zeta$ varies norm-continuously and has constant rank $\rank P_s(1) = \rank\Pi_s = m_s$. Equivalently, by unitary eigenvalue matching~\cite[Theorem~VI.4.1]{Bhatia1997}, $\Spec(U)$ partitions into $L$ disjoint closed disks $\overline{D}(\nu_s, \varepsilon)$ with orthogonal spectral projectors $\widetilde{\Pi}_s = P_s(1)$ of $U$ (and hence of $H$) of rank $m_s$, where each eigenvalue $\lambda_{s,j}$ of $H|_{\im\widetilde{\Pi}_s}$ obeys $\lambda_{s,j} = -\alpha - \frac{2\pi s}{L} + 2\pi k_{s,j} + \eta_{s,j}$ ($k_{s,j} \in \mathbb{Z}$) with $|\eta_{s,j}| \le 2\arcsin(\varepsilon/2) \le \frac{\pi}{3}\varepsilon$ (by convexity of $\arcsin$ on $[0, \frac{1}{2}]$, since $L \ge 3$ gives $\varepsilon/2 < \frac{1}{2}\sin(\pi/3) = \frac{\sqrt{3}}{4} < \frac{1}{2}$). Summing over $j = 1, \dots, m_r$ on clusters $L - r$ and $r$ cancels $-m_r\alpha$ and yields $|\Tr((\widetilde{\Pi}_{L-r} - \widetilde{\Pi}_r) H)| \ge 2\pi\delta_r - \frac{2\pi}{3} m_r\varepsilon$. Conversely, since $\Tr((\Pi_{L-r} - \Pi_r) H) = 0$ for $H \in \mathcal{H}_{\le 2}$, H\"older's inequality gives $|\Tr((\widetilde{\Pi}_{L-r} - \widetilde{\Pi}_r) H)| \le E(\|\widetilde{\Pi}_{L-r} - \Pi_{L-r}\|_1 + \|\widetilde{\Pi}_r - \Pi_r\|_1)$. For each $s \in \{r, L-r\}$, expanding $\Pi_s^\perp(U - V)\widetilde{\Pi}_s = (\Pi_s^\perp\widetilde{\Pi}_s)U|_{\im\widetilde{\Pi}_s} - V|_{\im\Pi_s^\perp}(\Pi_s^\perp\widetilde{\Pi}_s)$ in orthonormal eigenbases of $V|_{\im\Pi_s^\perp}$ and $U|_{\im\widetilde{\Pi}_s}$, where cross-eigenvalue distances are at least $2\sin(\pi/L) - \varepsilon > \sin(\pi/L)$, yields~\cite{DavisKahan1970,Bhatia1997}
\begin{equation}\label{eq:dk-frob}
\sin(\pi/L)\,\|\Pi_s^\perp \widetilde{\Pi}_s\|_F \;\le\; \bigl\|\Pi_s^\perp(U - V)\widetilde{\Pi}_s\bigr\|_F \;\le\; \varepsilon\,\|\widetilde{\Pi}_s\|_F \;=\; \sqrt{m_s}\,\varepsilon.
\end{equation}
Since $\rank\widetilde{\Pi}_s = \rank\Pi_s = m_s$ implies $\rank(\widetilde{\Pi}_s - \Pi_s) \le 2 m_s$ and $\|\widetilde{\Pi}_s - \Pi_s\|_F = \sqrt{2}\,\|\Pi_s^\perp \widetilde{\Pi}_s\|_F$, Cauchy--Schwarz yields $\|\widetilde{\Pi}_s - \Pi_s\|_1 \le \sqrt{2 m_s}\|\widetilde{\Pi}_s - \Pi_s\|_F \le \frac{2 m_s \varepsilon}{\sin(\pi/L)}$. Summing $s \in \{r, L - r\}$ ($m_{L-r} = m_r$) gives $2\pi\delta_r - \frac{2\pi}{3} m_r\varepsilon \le \frac{4 m_r E}{\sin(\pi/L)}\varepsilon$, which rearranges directly to Eq.~\eqref{eq:approx-floor}.
\end{proof}

\section[Power-of-Two Exclusion and Wieferich--Mirimanoff Laws]{\raggedright Power-of-Two Exclusion and Wieferich--Mirimanoff Laws}\label{sec:wieferich}

For the $n$-site cyclic shift $P_n := P_{(1,2,\dots,n)}$ ($L = n$), $c(P_n^t) = \gcd(n, t)$. Grouping $t \bmod n$ by $g = \gcd(n, t)$ expresses Eq.~\eqref{eq:mult-fourier} in terms of Ramanujan's sum $c_q(r) := \sum_{\gcd(a,q)=1} e^{-2\pi i a r/q} = \mu\bigl(\frac{q}{\gcd(q,r)}\bigr)\frac{\varphi(q)}{\varphi(q/\gcd(q,r))}$~\cite{Ramanujan1918}:
\begin{equation}\label{eq:ramanujan-mult}
m_r(P_n, d) \;=\; \frac{1}{n}\sum_{g \mid n} d^g\, c_{n/g}(r).
\end{equation}

\begin{figure}[t]
\centering
\begin{minipage}[b]{0.47\textwidth}
\centering
\begin{tikzpicture}
\begin{axis}[
    width=0.91\textwidth,
    height=5.4cm,
    ymode=log,
    title={\small (a) Bounded-energy synthesis error floor},
    title style={yshift=-1pt},
    xlabel={\small Interaction budget $E / \pi$ ($\|H\|_{\mathrm{op}} \le E$)},
    ylabel={\small Error floor $\min_\alpha \|e^{-iH} - e^{i\alpha}P_n\|_{\mathrm{op}}$},
    xmin=0.4, xmax=5.1,
    ymin=2.5e-3, ymax=0.35,
    xtick={0.5,1,2,3,4,5},
    xticklabels={$0.5$,$1$,$2$,$3$,$4$,$5$},
    grid=both,
    grid style={dashed, gray!30},
    tick label style={font=\footnotesize},
    legend style={font=\scriptsize, at={(0.97,0.97)}, anchor=north east, fill=white, draw=gray!50}
]
\addplot[very thick, solid, mark=*, mark size=1.8pt, color=blue!75!black] coordinates {
    (0.5, 0.112005) (1.0, 0.063066) (1.5, 0.043889) (2.0, 0.033656) (2.5, 0.027292) (3.0, 0.022952) (3.5, 0.019803) (4.0, 0.017414) (4.5, 0.015539) (5.0, 0.014029)
};
\addlegendentry{$n=3$ qubits ($\delta_{\mathrm{pt}}=\frac{1}{3}$)}

\addplot[very thick, dashed, mark=square*, mark size=1.7pt, mark options={solid}, color=red!75!black] coordinates {
    (0.5, 0.095372) (1.0, 0.052713) (1.5, 0.036422) (2.0, 0.027823) (2.5, 0.022509) (3.0, 0.018899) (3.5, 0.016287) (4.0, 0.014310) (4.5, 0.012760) (5.0, 0.011514)
};
\addlegendentry{$n=4$ qubits ($\delta_{\mathrm{pt}}=\frac{1}{2}$)}

\addplot[very thick, densely dotted, mark=triangle*, mark size=2.1pt, mark options={solid}, color=teal!75!black] coordinates {
    (0.5, 0.032766) (1.0, 0.017845) (1.5, 0.012261) (2.0, 0.009339) (2.5, 0.007542) (3.0, 0.006324) (3.5, 0.005446) (4.0, 0.004781) (4.5, 0.004261) (5.0, 0.003843)
};
\addlegendentry{$n=5$ qubits ($\delta_{\mathrm{pt}}=\frac{2}{5}$)}
\end{axis}
\end{tikzpicture}
\end{minipage}\hfill
\begin{minipage}[b]{0.50\textwidth}
\centering
\begin{tikzpicture}
\begin{axis}[
    width=0.69\textwidth,
    height=5.4cm,
    title={\small (b) Cyclic-shift status ($3 \le n \le 16$)},
    title style={yshift=-1pt},
    xlabel={\small Cycle length $n$},
    ylabel={\small Local dimension $d$},
    xmin=2.4, xmax=16.6,
    ymin=0.80, ymax=4.45,
    xtick={3,4,6,8,11,14,16},
    ytick={2,3,4},
    yticklabels={$2$ (qubit),$3$ (qutrit),$4$ (ququart)},
    grid=both,
    grid style={dashed, gray!30},
    tick label style={font=\footnotesize},
    legend style={font=\scriptsize, at={(0.98,0.03)}, anchor=south east, fill=white, draw=gray!50, cells={anchor=west}}
]
\addplot[only marks, mark=x, mark size=2.9pt, line width=0.95pt, color=red!75!black] coordinates {
    (3,2) (4,2) (5,2) (6,2) (7,2) (8,2) (9,2) (10,2) (11,2) (12,2) (13,2) (14,2) (15,2) (16,2) (3,3) (5,3) (6,3) (7,3) (8,3) (9,3) (10,3) (12,3) (13,3) (14,3) (15,3) (16,3) (3,4) (5,4) (6,4) (7,4) (9,4) (10,4) (11,4) (12,4) (13,4) (14,4) (15,4)
};
\addlegendentry{Obstructed ($\ell \ge 3$)}

\addplot[only marks, mark=o, mark size=2.6pt, line width=1.0pt, color=blue!78!black] coordinates {
    (11,3) (4,4) (8,4) (16,4)
};
\addlegendentry{Passes sieve (open)}

\addplot[only marks, mark=diamond*, mark size=3.4pt, draw=teal!60!black, fill=teal!80!black] coordinates {
    (4,3)
};
\addlegendentry{Certified $\ell = 2$ ($(4,3)$)}
\end{axis}
\end{tikzpicture}
\end{minipage}
\caption{(a)~Certified operator-norm error floor $\min_\alpha\|e^{-iH} - e^{i\alpha}P_n\|_{\mathrm{op}}$ versus generator norm budget $E/\pi$ across $n = 3, 4, 5$ qubits (Proposition~\ref{prop:approx-floor}). (b)~Partial-trace status of cyclic shifts $P_n$ ($3 \le n \le 16$) across qubits ($d=2$), qutrits ($d=3$), and ququarts ($d=4$), distinguishing proven obstructions ($\ell \ge 3$), unexcluded necessary-sieve survivors whose $2$-local realizability remains open, and the constructively certified $2$-local realization at $(n, d) = (4, 3)$ (Theorem~\ref{thm:qutrit4-sharp}).}
\label{fig:energy-floor}
\end{figure}
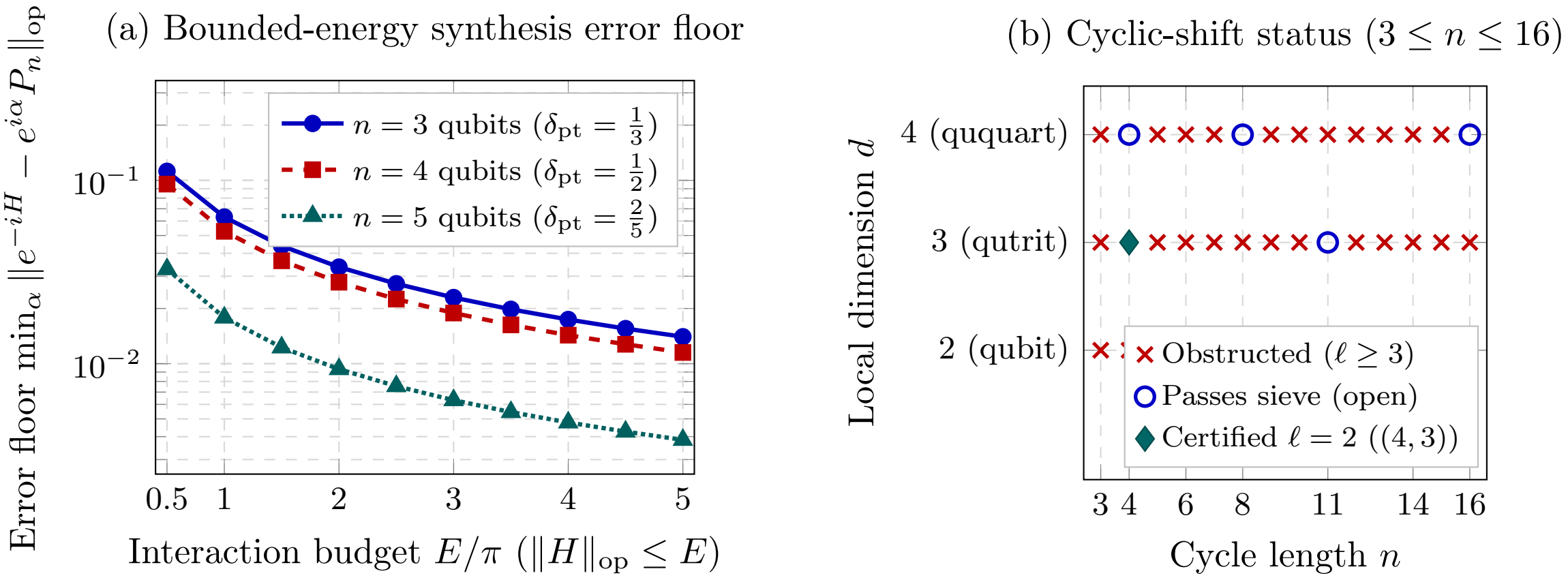

\begin{theorem}[Qubit Power-of-Two Exclusion, Wieferich Law, and Qudit Regimes]\label{thm:wieferich}
Consider the $n$-site cyclic shift $P_n$ on $(\mathbb{C}^d)^{\otimes n}$ ($n \ge 3$).
\begin{enumerate}
    \item \emph{Qubits ($d = 2$):} At $n = 2^a$ ($a \ge 2$) and $r = 2^{a-2}$, $m_{2^{a-2}}(P_{2^a}, 2) = 2^{2^a-a} + \sum_{k=1}^{a-2} 2^{2^{a-k}+k-a-1} - 1 = 2^{2^a-a} + \sum_{j=2}^{a-1} 2^{2^j - j - 1} - 1$ is odd ($m_1 = 3$ at $n=4$, $m_2 = 33$ at $n=8$, $m_4 = 4113$ at $n=16$), giving $\ell(P_{2^a}) \ge 3$ for all $a \ge 2$. More generally, $n \ge 3$ satisfies the necessary partial-trace condition~\eqref{eq:trace-int} at $d = 2$ if and only if $n = 2^\varepsilon \prod_{i=1}^s p_i^{a_i}$ ($\varepsilon \in \{0, 1\}$, $s \ge 1$, $3 \le p_1 < \dots < p_s$) where every odd prime-power divisor satisfies the generalized base-$2$ Wieferich congruence~\cite{Wieferich1909,Crandall1997,Dorais2011}
    \begin{equation}\label{eq:wieferich-cong}
    2^{p_i - 1} \;\equiv\; 1 \pmod{p_i^{a_i + 1}}.
    \end{equation}
    In particular, $\ell(P_n) \ge 3$ holds for every $3 \le n \le 1092$, and in $3 \le n < 6.7 \times 10^{15}$~\cite{Dorais2011} \emph{exactly} six integers $\{1093, 2186, 3511, 7022, 3{,}837{,}523, 7{,}675{,}046\}$ (where $3{,}837{,}523 = 1093 \times 3511$) pass Eq.~\eqref{eq:trace-int}, leaving at most six candidates below $6.7 \times 10^{15}$ for which $\ell(P_n) = 2$ remains open.
    \item \emph{General-$d$ qudits ($d \ge 2$):} Odd prime lengths $n = p$ pass Eq.~\eqref{eq:trace-int} if and only if $p^2 \mid (d^p - d)$ (leaving only the Mirimanoff primes $p = 11, 1{,}006{,}003, \dots$ unexcluded among odd primes on qutrits $d = 3$~\cite{Mirimanoff1910,Kloss1965JRNBS}). For $n = 2^a$ ($a \ge 2$): if $d \equiv 2 \pmod 4$, $\ell(P_{2^a}) \ge 3$ for all $a \ge 2$; if $d$ is odd, $n = 4$ passes Eq.~\eqref{eq:trace-int} ($m_1 = \frac{d^2(d^2-1)}{4}$ is even), while $d \equiv 3, 5 \pmod 8$ excludes all $a \ge 3$ (leaving only $\{4, 11, 22, 44\}$ unexcluded by Eq.~\eqref{eq:trace-int} across all $3 \le n \le 1000$ at $d = 3$); if $4 \mid d$, all $n = 2^a$ ($a \ge 2$) pass Eq.~\eqref{eq:trace-int} (Fig.~\ref{fig:energy-floor}(b)).
\end{enumerate}
\end{theorem}

The complete $2$-adic and $p$-adic proof of Theorem~\ref{thm:wieferich} is given in Appendix~\ref{app:ramanujan}.

\section[Multi-Pulse Contrasts and Certified Four-Qutrit Realization]{\raggedright Multi-Pulse Contrasts and Certified Four-Qutrit Realization}\label{sec:qutrit}

\begin{proposition}[Cycle-Type Census and Multi-Pulse Energy Bypass]\label{prop:bypasses}\leavevmode
\begin{enumerate}
    \item \emph{General cycle types $\lambda = (c_1,\dots,c_k) \vdash n$:} For $\pi \in S_n \setminus \{\mathrm{id}\}$ of cycle type $\lambda$ ($L = \lcm(\lambda) \ge 2$), $m_r(\pi, d) = \frac{1}{L}\sum_{g \mid L} d^{\sum_{j=1}^k \gcd(c_j, g)} c_{L/g}(r)$, and Theorem~\ref{thm:perm-trace} excludes $50.0\%$ to $82.6\%$ of nontrivial conjugacy classes across $S_3, \dots, S_{16}$ on qubits (Fig.~\ref{fig:wieferich}, Table~\ref{tab:sn}).
    \item \emph{Ancilla spectator doubling, odd-prime persistence, and two-pulse Floquet bypass ($n \ge 3$, $d \ge 2$):} Adjoining one idle qubit $P_\pi \otimes I_2$ doubles $m_r \mapsto 2 m_r$ (removing half-integer parity defects such as $P_4$ on qubits from Eq.~\eqref{eq:trace-int} without settling $\ell(P_4 \otimes I_2) = 2$, whereas odd-prime defects such as $P_3 \otimes I_2^{\otimes k}$ with $\frac{2\cdot 1\cdot 2^{k+1}}{3} \notin \mathbb{Z}$ remain obstructed under arbitrarily many idle qubits $k \ge 0$). Conversely, factoring $(1, 2, \dots, n) = \tau_2 \tau_1$ into two involutions in the dihedral group $D_n$ ($|\tau_1| = \lfloor n/2\rfloor$ and $|\tau_2| = \lfloor(n-1)/2\rfloor$ commuting disjoint swaps, $|\tau_1| + |\tau_2| = n - 1$) synthesizes $P_n = e^{-i H^{(2)}} e^{-i H^{(1)}}$ exactly in \emph{two} $2$-local $\mathrm{SU}(d)$-invariant pulses $H^{(s)} = \frac{\pi}{2}\sum_{(u,v)\in\tau_s}(I - \SWAP_{u,v}) \in \mathcal{H}_{\le 2}$ of uncentered norm sum $\|H^{(1)}\|_{\mathrm{op}} + \|H^{(2)}\|_{\mathrm{op}} = (n - 1)\pi$ ($3\pi$ at $n = 4$), or $\frac{n-1}{2}\pi$ ($\frac{3\pi}{2}$ at $n = 4$) up to global phase via spectrally centered $\widetilde{H}^{(s)} := -\frac{\pi}{2}\sum_{(u,v)\in\tau_s}\SWAP_{u,v}$.
\end{enumerate}
\end{proposition}

\begin{proof}
Part~(1) follows from $c(\pi^t) = \sum_{j=1}^k \gcd(c_j, t)$; Part~(2) follows from $\Spec(P_\pi \otimes I_2) = \Spec(P_\pi)^{\sqcup 2}$ (with $3 \nmid 2^{k+2}$ for all $k \ge 0$) and $1$-based reflections $\tau_1(j) = n + 1 - j$ ($1 \le j \le n$) and $\tau_2(1) = 1$, $\tau_2(j) = n + 2 - j$ ($2 \le j \le n$), which satisfy $\tau_2(\tau_1(j)) = j + 1$ ($1 \le j \le n - 1$) and $\tau_2(\tau_1(n)) = 1$ with $|\tau_1| = \lfloor n/2\rfloor$ and $|\tau_2| = \lfloor(n-1)/2\rfloor$ commuting disjoint swaps (each $\frac{\pi}{2}(I - \SWAP_{u,v})$ having eigenvalues $\{0, \pi\}$ and norm $\pi$, while $-\frac{\pi}{2}\SWAP_{u,v}$ has eigenvalues $\{\pm\frac{\pi}{2}\}$ and norm $\frac{\pi}{2}$, yielding $e^{-i\widetilde{H}^{(2)}}e^{-i\widetilde{H}^{(1)}} = i^{n-1} P_n$).
\end{proof}

\begin{figure}[t]
\centering
\begin{minipage}[b]{0.485\textwidth}
\centering
\begin{tikzpicture}
\begin{axis}[
    width=0.92\textwidth,
    height=5.4cm,
    ybar,
    bar width=5.1pt,
    title={\small (a) Cyclic shift $P_n$ defect ($d=2$)},
    title style={yshift=-1pt},
    xlabel={\small Number of qubits $n$},
    ylabel={\small $\delta_{\mathrm{pt}}(P_n, 2) = \max_r \operatorname{dist}(2r m_r/n, \mathbb{Z})$},
    xmin=2.3, xmax=16.7,
    ymin=0, ymax=0.68,
    xtick={3,4,6,8,10,12,14,16},
    ytick={0, 0.25, 0.50},
    yticklabels={$0$, $0.25$, $0.50$},
    grid=both,
    grid style={dashed, gray!32},
    tick label style={font=\footnotesize},
    legend style={font=\scriptsize, at={(0.97,0.96)}, anchor=north east, fill=white, draw=gray!50}
]
\addplot[fill=red!68!black!78!white, draw=red!70!black, line width=0.6pt] coordinates {
    (3, 0.333333)
    (4, 0.500000)
    (5, 0.400000)
    (6, 0.333333)
    (7, 0.428571)
    (8, 0.500000)
    (9, 0.444444)
    (10, 0.400000)
    (11, 0.454545)
    (12, 0.333333)
    (13, 0.461538)
    (14, 0.428571)
    (15, 0.466667)
    (16, 0.500000)
};
\addlegendentry{Obstructed ($\delta_{\mathrm{pt}} > 0,\; \ell \ge 3$)}
\end{axis}
\end{tikzpicture}
\end{minipage}\hfill
\begin{minipage}[b]{0.485\textwidth}
\centering
\begin{tikzpicture}
\begin{axis}[
    width=0.92\textwidth,
    height=5.4cm,
    title={\small (b) Excluded classes in $S_n$ ($d=2$)},
    title style={yshift=-1pt},
    xlabel={\small Number of qubits $n$},
    ylabel={\small Excluded conjugacy classes (\%)},
    xmin=2.6, xmax=16.4,
    ymin=42, ymax=90,
    xtick={3,5,7,9,11,13,16},
    ytick={50,60,70,80,90},
    grid=both,
    grid style={dashed, gray!32},
    tick label style={font=\footnotesize},
    legend style={font=\scriptsize, at={(0.03,0.96)}, anchor=north west, fill=white, draw=gray!50}
]
\addplot[very thick, color=blue!72!black, mark=*, mark size=1.9pt] coordinates {
    (3, 50.00)
    (4, 50.00)
    (5, 50.00)
    (6, 50.00)
    (7, 64.29)
    (8, 61.90)
    (9, 65.52)
    (10, 65.85)
    (11, 72.73)
    (12, 72.37)
    (13, 77.00)
    (14, 78.36)
    (15, 82.29)
    (16, 82.61)
};
\addlegendentry{Excluded fraction in $S_n \setminus \{e\}$}
\end{axis}
\end{tikzpicture}
\end{minipage}
\caption{(a)~Fractional partial-trace defect $\delta_{\mathrm{pt}}(P_n, 2)$ across $3 \le n \le 16$ qubits (strictly positive for all $3 \le n \le 1092$, Theorem~\ref{thm:wieferich}(1)). (b)~Percentage of nontrivial conjugacy classes in $S_n$ ($3 \le n \le 16$) excluded from $2$-local stationary realization on qubits (Table~\ref{tab:sn}).}
\label{fig:wieferich}
\end{figure}
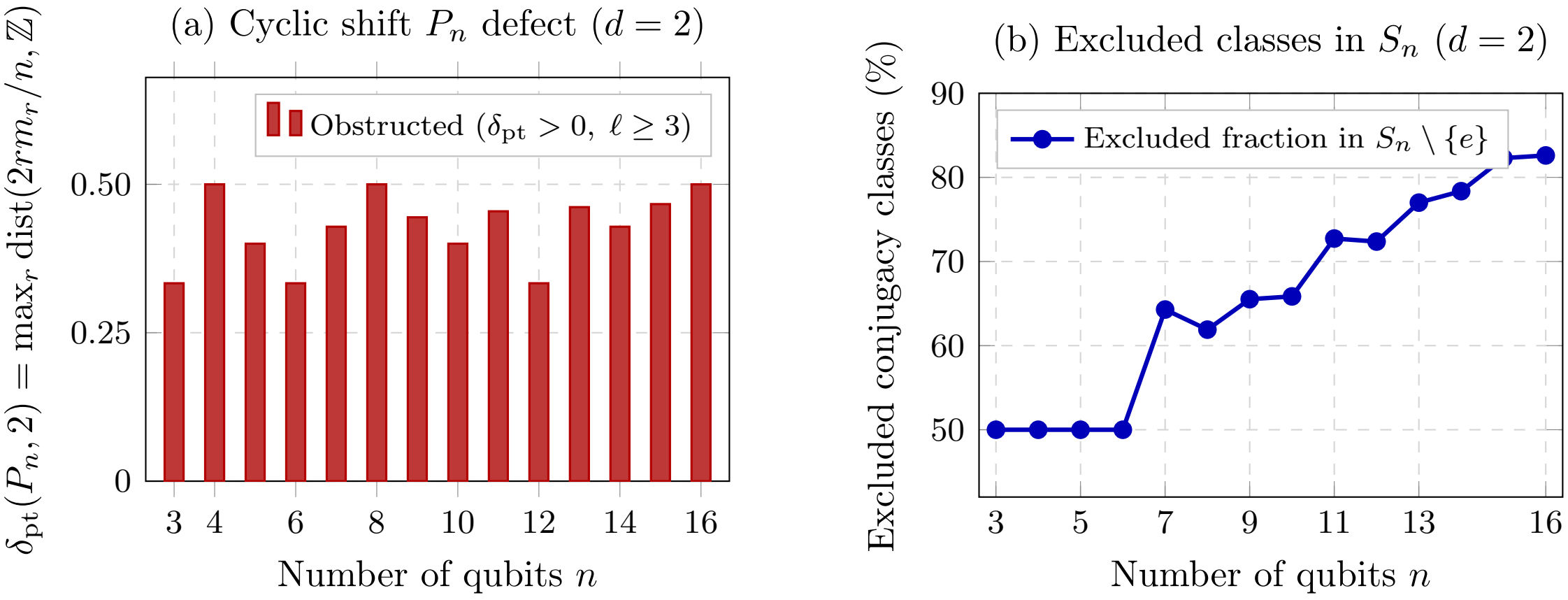

\begin{table}[t]
\centering
\footnotesize
\caption{Symmetry-free $2$-local obstruction census across nontrivial conjugacy classes of $S_n$ ($3 \le n \le 16$) on qubits ($d = 2$).}
\label{tab:sn}
\resizebox{\textwidth}{!}{%
\begin{tabular}{@{}lrrrrrrrrrrrrrr@{}}
\toprule
$n$ & $3$ & $4$ & $5$ & $6$ & $7$ & $8$ & $9$ & $10$ & $11$ & $12$ & $13$ & $14$ & $15$ & $16$ \\
\midrule
Nontrivial classes & $2$ & $4$ & $6$ & $10$ & $14$ & $21$ & $29$ & $41$ & $55$ & $76$ & $100$ & $134$ & $175$ & $230$ \\
Obstructed ($\ell \ge 3$) & $1$ & $2$ & $3$ & $5$ & $9$ & $13$ & $19$ & $27$ & $40$ & $55$ & $77$ & $105$ & $144$ & $190$ \\
Excluded (\%) & $50.0$ & $50.0$ & $50.0$ & $50.0$ & $64.3$ & $61.9$ & $65.5$ & $65.9$ & $72.7$ & $72.4$ & $77.0$ & $78.4$ & $82.3$ & $82.6$ \\
\bottomrule
\end{tabular}%
}
\end{table}

\begin{samepage}
\begin{theorem}[Certified Two-Local Four-Qutrit Realization and Sharpness of the $n = 4$ Qubit-to-Qutrit Transition]\label{thm:qutrit4-sharp}
At the smallest-dimension cyclic-shift survivor $(n, d) = (4, 3)$ ($n \ge 3$, $D = 81$, $m_1 = m_3 = 18$, $\frac{2\cdot 1\cdot 18}{4} = 9 \in \mathbb{Z}$), there exists an exact translation-invariant ($[H_*, P_{(1234)}] = 0$) ancilla-free stationary $2$-local Hermitian Hamiltonian $H_* = \frac{\pi}{2} X_* \in \mathcal{H}_{\le 2}((\mathbb{C}^3)^{\otimes 4})$ with real algebraic coupling coefficients after normalization by $\pi/2$ (i.e., $X_*$ has certified nonzero real algebraic coupling coefficients in the Gaussian-integer $C_4$-orbit Gell-Mann basis, whereas the coupling coefficients of $H_*$ lie in $\frac{\pi}{2}(\mathbb{R}\cap\overline{\mathbb{Q}})\setminus\{0\}$ and are transcendental~\cite{Lindemann1882}), trace $\Tr(H_*) = -123\pi$ ($\Tr(X_*) = -246$), spectrum $\Spec(H_*) \subset [-38\pi, +33\pi]$, and operator norm $\|H_*\|_{\mathrm{op}} = 38\pi$ ($35.5\pi$ under optimal global phase centering at $\alpha_* = 2.5\pi$) satisfying $e^{-iH_*} = P_{(1234)}$. Consequently, $\ell\bigl(P_{(1234)}\text{ on }(\mathbb{C}^3)^{\otimes 4}\bigr) = 2$.
\end{theorem}
\end{samepage}

\begin{proof}
By Burnside orbit counting on the $1 + 4\cdot 8 + \binom{4}{2}\cdot 8^2 = 417$-dimensional $2$-local Hermitian space $\mathcal{H}_{\le 2}((\mathbb{C}^3)^{\otimes 4})$ under $C_4 = \langle P_{(1234)}\rangle$, the $P_{(1234)}$-invariant subspace $\mathcal{H}_{\le 2}^{P_4}((\mathbb{C}^3)^{\otimes 4})$ has exact real dimension $1 + 8 + 64 + \binom{9}{2} = 109$ ($1$ global identity, $8$ translation-summed $1$-qutrit Gell-Mann terms, $64$ nearest-neighbor $2$-qutrit couplings, and $36$ swap-symmetric antipodal $(1,3)/(2,4)$ couplings on $K_4$). In the $C_4$ Fourier decomposition $P_{(1234)}|_{\mathcal{V}_r} = i^r I_{d_r}$ ($d_r = 24, 18, 21, 18$), writing $H(u) = \frac{\pi}{2} X(u)$ ($u \in \mathbb{R}^{109}$) block-diagonalizes $X(u) \cong \bigoplus_{r=0}^3 X_r(u)$. Because cyclic reflection acts identically on reduced two-qutrit marginals across $r = 1$ and $r = 3$, $\Tr(X_1(u)) \equiv \Tr(X_3(u))$ holds identically on $\mathcal{H}_{\le 2}^{P_4}$, reducing exact eigenvalue matching ($X_r \sim \diag(k_{r,1},\dots,k_{r,d_r})$, $k_{r,a} \equiv -r \pmod 4$, Appendix~\ref{app:krawczyk}) to $80$ Lagrange-normalized characteristic-polynomial equations $F_{r,a}(x) = 0$ ($(r, a) \neq (3, 18)$) in $\mathbb{Q}[x_1,\dots,x_{80}]^{80}$ after pinning $29$ redundant coordinates to exact $16$-bit dyadic rationals ($109 = 80 + 29$). Evaluating Krawczyk's operator~\cite{Krawczyk1969,Rump2010Acta} with an explicit rational preconditioner $R \in \mathbb{Q}^{80\times 80}$ on $B = B_\infty(x_0, 10^{-50}) \subset \mathbb{R}^{80}$ around the $300$-bit dyadic midpoint $x_0$ via pivot-free (inversion-free) Faddeev--LeVerrier adjugate recursion certifies $\|R F(x_0)\|_\infty \le 1.4431 \times 10^{-74} < 1.45 \times 10^{-74}$ and $\|I_{80} - R\,DF(B)\|_\infty \le 3.6799 \times 10^{-27} < 3.68 \times 10^{-27} < 1$, giving $\|K(B) - x_0\|_\infty \le 1.4468 \times 10^{-74} < 1.45368 \times 10^{-74}$ and contraction ratio $K_\infty / r \le 1.4468 \times 10^{-24} < 1.45368 \times 10^{-24} < 1$ in $320$-bit outward-rounded interval arithmetic (and $\|R F(x_0)\|_\infty \le 1.1135 \times 10^{-74} < 1.12 \times 10^{-74}$, $\|I_{80} - R\,DF(B)\|_\infty \le 3.6799 \times 10^{-27} < 3.68 \times 10^{-27} < 1$, $\|K(B) - x_0\|_\infty \le 1.1172 \times 10^{-74} < 1.12368 \times 10^{-74}$, $K_\infty / r \le 1.1172 \times 10^{-24} < 1.12368 \times 10^{-24} < 1$ in $320$-bit \texttt{FLINT}/\texttt{Arb} ball arithmetic), proving existence, local uniqueness, and Jacobian nonsingularity of an exact real-algebraic normalized generator $X_*$ ($H_* = \frac{\pi}{2} X_*$).
\end{proof}

\section[Discussion]{\raggedright Discussion}\label{sec:discussion}

Theorems~\ref{thm:perm-trace}--\ref{thm:qutrit4-sharp} and Proposition~\ref{prop:approx-floor} connect single-pulse symmetry-free analog gate synthesis directly to Fermat-quotient number theory. Whereas $1$D spatial QCA index theory and Frobenius light-cone bounds~\cite{Gross2012CMP,Ranard2022AHP,YinLucasStephen2024PRA} rely on geometric distance decay along a $1$D chain and restrict all local dimensions $d \ge 2$ equally, removing spatial geometry restrictions exposes a sharp dimension-dependent phenomenon on the complete interaction graph $K_n$: two-site partial-trace $\sigma \leftrightarrow \sigma^{-1}$ invariance forbids exact and bounded-norm approximate single-pulse ancilla-free $2$-local cyclic shifts across all $n = 2^a \ge 4$ and all $3 \le n \le 1092$ on qubits ($d = 2$), yet elevating the local Hilbert-space dimension to qutrits ($d = 3$) permits an exact single-pulse $2$-local four-site cyclic shift $P_{(1234)}$ on $K_4$.

For prospective analog quantum control designs---such as all-to-all or programmable trapped-ion qudit registers~\cite{Ringbauer2022NatPhys}, superconducting multi-level transmon couplings~\cite{Wang2020Qudits}, and Floquet-engineered spin architectures~\cite{Eckardt2017}---two theoretical and operational consequences follow. First, in few-site registers ($3 \le n \le 8$, where $m_r = \Theta(d^n/n)$ is moderate; Fig.~\ref{fig:energy-floor}(a)), Proposition~\ref{prop:approx-floor} provides an analytical benchmark complementing quantum speed limits~\cite{Wiedmann2026JPhysA,NelsonBarnes2026PRA}: any unmodulated single-pulse protocol achieving operator-norm gate error $\min_{\alpha\in\mathbb{R}}\|e^{-iH} - e^{i\alpha}P_\pi\|_{\mathrm{op}}$ strictly below Eq.~\eqref{eq:approx-floor} (or average gate infidelity $1 - F_{\mathrm{avg}} < \varepsilon_{\mathrm{floor}}^2 / [2(d^n + 1)]$) under a two-body dimensionless generator budget $\|H\|_{\mathrm{op}} \le E$ must invoke auxiliary link modes~\cite{Banchi2016npj}, effective three-body couplings, or time-dependent modulation (at large $n$, the $1/m_r$ factor in Eq.~\eqref{eq:approx-floor} decays exponentially as $\Theta(n / d^n)$).

Second, on four qutrits ($n = 4, d = 3$), it is instructive to distinguish the dimensionless generator norm $\|H\|_{\mathrm{op}}$, the integrated dimensionless control pulse area $\mathcal{A} := \hbar^{-1}\int_0^T \|H_{\mathrm{phys}}(t)\|_{\mathrm{op}}\,dt$ (which equals $\|H\|_{\mathrm{op}}$ for a constant Hamiltonian $H_{\mathrm{phys}} = (\hbar / T) H$ applied over physical gate duration $T$, so a physical energy ceiling $\|H_{\mathrm{phys}}\|_{\mathrm{op}} \le J_{\max}$ requires $T \ge \hbar\|H\|_{\mathrm{op}} / J_{\max}$, with equality when the specific construction saturates $\|H_{\mathrm{phys}}\|_{\mathrm{op}} = J_{\max}$), and global norm minimality. Our certified single-pulse generator $H_* = (\pi/2) X_*$ has uncentered norm $\|H_*\|_{\mathrm{op}} = 38\pi$ at $\alpha = 0$, $36\pi$ under the integer-$2\pi$ shift $H_* + 2\pi I_{81}$, and $35.5\pi$ under optimal global phase centering $\|H_* + 2.5\pi I_{81}\|_{\mathrm{op}} = 35.5\pi$, whereas the two-pulse dihedral SWAP schedule of Proposition~\ref{prop:bypasses}(2) achieves uncentered pulse-area sum $\|H^{(1)}\|_{\mathrm{op}} + \|H^{(2)}\|_{\mathrm{op}} = 2\pi + \pi = 3\pi$ and phase-centered pulse-area sum $\frac{3\pi}{2}$. The phase-centered ratio $35.5\pi / (1.5\pi) = 71/3 \approx 23.67$ quantifies the pulse-area overhead of the certified construction resulting from multi-branch $2\pi$ spectral winding ($\Tr H_{*,1} = \Tr H_{*,3} = -9\pi$, $\Tr H_* = -123\pi$), rather than a proved lower bound across all $2$-local branch assignments. Determining the minimal possible single-pulse $2$-local norm on $(n, d) = (4, 3)$, as well as determining whether unexcluded necessary-sieve survivors such as $n = 1093$ on qubits, $n = 11, 22, 44$ on qutrits, or $n = 4, 8, 16$ on ququarts admit $2$-local realizations or encounter higher-moment obstructions (which would establish strict insufficiency of Eq.~\eqref{eq:trace-int} for $L \ge 3$), remain open mathematical problems.

\appendix
\section[Proof of Theorem~\ref{thm:wieferich}]{\raggedright Proof of Theorem~\ref{thm:wieferich}}\label{app:ramanujan}

\emph{Part~(1), Step~1 (Necessity of $4 \nmid n$ for Eq.~\eqref{eq:trace-int}):} Suppose $n = 2^a w$ ($a \ge 2$, $w \ge 1$ odd), let $w_{\mathrm{rad}} := \prod_{p\mid w} p$ ($= 1$ if $w = 1$), and set $r := 2^{a-2}(w/w_{\mathrm{rad}}) \in \{1,\dots,n-1\}$. Nonzero $c_{n/g}(r)$ requires squarefree $(n/g)/\gcd(n/g, r)$, forcing $2 \mid g$. At $g = 2$, $c_{n/2}(r) = \pm 2^{a-2}(w/w_{\mathrm{rad}})$ gives $v_2(2^2 c_{n/2}(r)) = a$, whereas every even divisor $g \ge 4$ satisfies $g - v_2(g) \ge 2$ and hence $v_2(2^g c_{n/g}(r)) \ge g + \max(0, a - v_2(g) - 1) \ge a + 1$ (and for $v_2(g) = a$, $g \ge 2^a \ge a + 2$). Thus $m_r = \frac{1}{2^a w}\sum_{g\mid n} 2^g c_{n/g}(r)$ is odd, and since $2 w_{\mathrm{rad}}$ is even, $\frac{2r m_r}{n} = \frac{m_r}{2 w_{\mathrm{rad}}} \notin \mathbb{Z}$ (at $w = 1$, grouping $g = 2^{a-j}$ directly yields the closed-form sum of Theorem~\ref{thm:wieferich}(1)).

\emph{Step~2 (Necessity of~\eqref{eq:wieferich-cong} for Eq.~\eqref{eq:trace-int}):} Suppose $p^k \parallel n$ ($p \ge 3$ prime, $k \ge 1$) and set $M := n / p^k$ ($\gcd(p, M) = 1$). Every divisor $u \mid M$ satisfies $1 \le u \le M < n$ and $v_p(u) = 0$, so Eq.~\eqref{eq:trace-int} at $r = u$ requires $p^k \mid m_u \iff p^{2k} \mid (n\,m_u)$ for \emph{every} $u \mid M$, where multiplicativity of Ramanujan's sum reduces $n\,m_u$ to $\sum_{h \mid M}(2^{p^k h} - 2^{p^{k-1}h})c_{M/h}(u)$ (since $c_{p^{k-j}}(u)$ equals $1$ at $j = k$, $-1$ at $j = k - 1$, and $0$ for $j \le k - 2$). Because $(M/h) \mid M$ implies $\gcd(M/h, a) = \gcd(M/h, \gcd(M, a))$, grouping $1 \le a \le M$ by $u = \gcd(M, a)$ gives $\sum_{u \mid M}\varphi(M/u) c_{M/h}(u) = \sum_{a=1}^M c_{M/h}(a) = M\,\delta_{h, M}$, whence $\sum_{u \mid M}\varphi(M/u)(n\,m_u) = M(2^n - 2^{n/p}) \equiv 0 \pmod{p^{2k}}$. Since $\gcd(p, 2^{n/p} M) = 1$, $p^{2k} \mid (2^{n - n/p} - 1)$, and Lifting-the-Exponent (with $\gcd(p, M) = 1$ giving $v_p(2^{(p-1)M} - 1) = v_p(2^{p-1} - 1)$) yields $v_p(2^{n - n/p} - 1) = v_p(2^{p-1} - 1) + k - 1 \ge 2k \iff v_p(2^{p-1} - 1) \ge k + 1$. Since $1093$ and $3511$ are the sole primes below $6.7\times 10^{15}$ satisfying $2^{p-1} \equiv 1 \pmod{p^2}$~\cite{Dorais2011} and neither satisfies $2^{p-1} \equiv 1 \pmod{p^3}$, only $a_i = 1$ occurs in this range, yielding the six products $2^\varepsilon \cdot 1093^{\alpha} \cdot 3511^{\beta}$ ($\varepsilon \in \{0,1\}$, $(\alpha,\beta) \in \{(1,0),(0,1),(1,1)\}$).

\emph{Step~3 (Sufficiency of~\eqref{eq:wieferich-cong} for Eq.~\eqref{eq:trace-int}):} Suppose $n = 2^\varepsilon \prod_{i=1}^s p_i^{a_i}$ ($\varepsilon \le 1$) obeys~\eqref{eq:wieferich-cong}, and fix $1 \le r < n$. Clearly $v_2(2r m_r/n) \ge 0$, and for any $p = p_i$ ($a = a_i$, $b := v_p(r)$) with $b \ge a$, $v_p(2r m_r/n) \ge b - a \ge 0$ immediately. If $b < a$, writing $g = p^u h$ ($p \nmid h$) restricts $c_{n/g}(r) \neq 0$ to $u \ge \max(0, a - b - 1)$, where Lifting-the-Exponent gives $v_p(2^{p^{u+1}h} - 2^{p^u h}) = v_p(2^{p-1}-1) + u \ge (a + 1) + (a - b - 1) = 2a - b$. Telescoping gives $2^{p^u h} \equiv 2^{p^a h} \pmod{p^{2a-b}}$ for all $u$ with $c_{p^{a-u}}(r) \neq 0$, and multiplicativity together with $\sum_{u=0}^a c_{p^{a-u}}(r) = 0$ (since $p^a \nmid r$ when $b < a$) yields
\begin{equation}
\begin{aligned}
\sum_{g \mid n} 2^g c_{n/g}(r) &\;\equiv\; \sum_{h \mid (n/p^a)} 2^{p^a h} c_{(n/p^a)/h}(r) \sum_{u=0}^{a} c_{p^{a-u}}(r) \\
&\;=\; 0 \pmod{p^{2a - b}},
\end{aligned}
\end{equation}
so $v_p(m_r) \ge a - b$ and $v_p(2r m_r/n) \ge 0$.

\emph{Part~(2):} For odd prime $p$, $m_r(P_p, d) = \frac{d^p - d}{p}$ ($1 \le r < p$) and $\gcd(2r, p) = 1$, so Eq.~\eqref{eq:trace-int} holds if and only if $p^2 \mid (d^p - d)$. For $n = 2^a$ ($a \ge 2$): if $d \equiv 2 \pmod 4$, $r = 2^{a-2}$ gives $v_2(d^2 c_{2^{a-1}}(r)) = a$ and $v_2(d^g c_{2^a/g}(r)) \ge a + 1$ for even $g \ge 4$, so $m_r$ is odd and $\frac{2r m_r}{2^a} = \frac{m_r}{2} \notin \mathbb{Z}$; if $d$ is odd and $n = 4$, $8 \mid (d^2 - 1)$ makes $m_1 = \frac{d^2(d^2-1)}{4}$ even; if $d \equiv 3, 5 \pmod 8$ and $a \ge 3$, testing $r = 1$ gives $m_1 = \frac{d^{2^a} - d^{2^{a-1}}}{2^a}$ with $v_2(d^{2^{a-1}} - 1) = v_2(d^2 - 1) + a - 2 = a + 1$, whence $v_2(m_1) = 1$ and $\frac{2 m_1}{2^a} = \frac{m_1}{2^{a-1}} \notin \mathbb{Z}$; finally, if $4 \mid d$, $r = 2^{a-1}$ gives $\frac{2r m_r}{2^a} = m_r \in \mathbb{Z}$, while for $b := v_2(r) \le a - 2$ every nonzero term has $g = 2^u$ ($u \ge a - b - 1 \ge 1$) with $v_2(d^g c_{2^{a-u}}(r)) \ge 2^{u+1} + \max(0, a - u - 1) \ge 2a - b$, ensuring $v_2(m_r) \ge a - b$ and $\frac{2r m_r}{2^a} \in \mathbb{Z}$. Moreover, at $d = 3$, any composite survivor $n \ge 3$ satisfies $v_p(3^{p-1} - 1) \ge k + 1$ for every prime $p > 3$ with $p^k \parallel n$ (repeating Step~2 with base $3$), $3 \nmid n$ (if $n = 3^k M$ with $k \ge 1$ and $3 \nmid M$, setting $r = 3^{k-1} M / M_{\mathrm{rad}}$ isolates $v_3(3^1 c_n(r)) = k$ against $v_3(3^g c_{n/g}(r)) \ge k + 1$ for all $g \ge 2$, giving $3 \nmid m_r$), and $8 \nmid n$: if $n = 2^a w$ ($a \ge 3$, $w \ge 1$ odd), evaluating Eq.~\eqref{eq:ramanujan-mult} at $r = w$ via $c_{2^{a-u}}(w) = \mu(2^{a-u})$ (nonzero only for $u \in \{a - 1, a\}$) and $c_{w/h}(w) = \varphi(w/h)$ yields $n\, m_w = \sum_{h \mid w}(3^{2^a h} - 3^{2^{a-1} h})\varphi(w/h)$, where every odd $h \mid w$ obeys $3^h \equiv 3 \pmod 8$ and hence $v_2(3^{2^a h} - 3^{2^{a-1} h}) = v_2(3^{2h} - 1) + (a - 2) = a + 1$ by $2$-adic Lifting-the-Exponent, while $\varphi(w/h)$ is odd solely at $h = w$ ($\varphi(1) = 1$) and even for every proper divisor $h < w$ (as odd $w/h \ge 3$ has an odd prime factor), isolating a unique minimum-valuation summand $v_2(n\, m_w) = a + 1$ and giving $v_2(m_w) = 1 < a - 1$, so $\frac{2w m_w}{2^a w} = \frac{m_w}{2^{a-1}} \notin \mathbb{Z}$; since $11^3 \nmid (3^{10} - 1)$ and the next Mirimanoff prime is $1{,}006{,}003$~\cite{Kloss1965JRNBS}, $\{4, 11, 22, 44\}$ are the sole survivors across $3 \le n \le 1000$ (and up to $1{,}006{,}002$).

\section[Target Branch Spectra and Krawczyk Contraction Specification for Theorem~\ref{thm:qutrit4-sharp}]{\raggedright Target Branch Spectra and Krawczyk Contraction Specification for Theorem~\ref{thm:qutrit4-sharp}}\label{app:krawczyk}

Writing $H(u) = \frac{\pi}{2} X(u)$ ($u \in \mathbb{R}^{109}$) in the Gaussian-integer $C_4$-orbit Gell-Mann basis $\{B_0,\dots,B_{108}\} \subset \mathbb{Z}[i]^{81\times 81}$ of $\mathcal{H}_{\le 2}^{P_4}((\mathbb{C}^3)^{\otimes 4})$, exact realization $e^{-iH(u)} = P_{(1234)}$ holds if and only if each Hermitian Fourier block $X_r(u)$ ($r \in \{0, 1, 2, 3\}$, dimensions $d_r = 24, 18, 21, 18$) matches an integer spectrum $k_{r,a} \equiv -r \pmod 4$. Using the orthogonal $C_4$-orbit basis matrices $W_r \in \mathbb{Z}[i]^{81\times d_r}$ ($W_r^\dagger W_r = D_r$ with diagonal entries in $\{1, 2, 4\}$), the scaled similarity blocks $A_r(u) := 4 D_r^{-1} W_r^\dagger X(u) W_r \sim 4 X_r(u)$ have purely Gaussian-integer linear coefficients in $u$. The certified normalized root $X_* = X(u_*)$ realizes the pairwise-distinct within-sector integer targets:
\begin{itemize}
    \item $r = 0$ ($24$ eigenvalues): $\{-76$, $-64$, $-56$, $-52$, $-44$, $-40$, $-36$, $-28$, $-24$, $-20$, $-12$, $-8$, $-4$, $0$, $8$, $12$, $16$, $24$, $28$, $36$, $40$, $52$, $56$, $60\}$ ($\sum_a k_{0,a} = -132$);
    \item $r = 1$ ($18$ eigenvalues): $\{-53$, $-49$, $-33$, $-29$, $-21$, $-17$, $-13$, $-9$, $-5$, $3$, $7$, $11$, $15$, $19$, $27$, $39$, $43$, $47\}$ ($\sum_a k_{1,a} = -18$);
    \item $r = 2$ ($21$ eigenvalues): $\{-66$, $-54$, $-50$, $-46$, $-38$, $-34$, $-26$, $-22$, $-14$, $-10$, $-6$, $2$, $6$, $14$, $18$, $22$, $30$, $38$, $42$, $50$, $66\}$ ($\sum_a k_{2,a} = -78$);
    \item $r = 3$ ($18$ eigenvalues): $\{-55$, $-47$, $-35$, $-31$, $-23$, $-19$, $-15$, $-11$, $-7$, $1$, $5$, $13$, $17$, $21$, $25$, $33$, $49$, $61\}$ ($\sum_a k_{3,a} = -18$).
\end{itemize}
Across all $81$ eigenvalues, $\Tr(X_*) = -132 - 18 - 78 - 18 = -246$ (fixing $u_{*,0} = -246/81 = -82/27$ and $\Tr(H_*) = -123\pi$), $\min k_{r,a} = -76$, and $\max k_{r,a} = +66$, giving $\|H_*\|_{\mathrm{op}} = 38\pi$ uncentered, $\|H_* + 2\pi I_{81}\|_{\mathrm{op}} = 36\pi$, and $\min_{\alpha\in\mathbb{R}}\|H_* + \alpha I_{81}\|_{\mathrm{op}} = \frac{66 - (-76)}{4}\pi = 35.5\pi$ at $\alpha_* = 2.5\pi$. Pinning $29$ redundant coordinates to exact nonzero $16$-bit dyadic rationals $a_s / 2^{16}$ leaves $80$ active variables $x \in \mathbb{R}^{80}$ and the $80$ scaled Lagrange-normalized polynomial equations $F_{r,a}(x) := \det(4 k_{r,a} I_{d_r} - A_r(u(x))) / \prod_{b\neq a}(4 k_{r,a} - 4 k_{r,b}) = 4\det(k_{r,a} I_{d_r} - X_r(u(x))) / \prod_{b\neq a}(k_{r,a} - k_{r,b}) = 0$ omitting only $(r, a) = (3, 18)$ (because $A_r(u)$ is similar to the Hermitian matrix $4 X_r(u)$, every coefficient of $\det(z I_{d_r} - A_r(u(x)))$ lies in $\mathbb{Q}[x_1,\dots,x_{80}]$). At any root $F(x_*) = 0$, the monic real degree-$d_r$ polynomials $p_r(z) := \det(z I_{d_r} - X_r(u(x_*)))$ vanish at all $d_r$ distinct targets for $r \in \{0, 1, 2\}$ (forcing $p_r(z) = \prod_{a=1}^{d_r}(z - k_{r,a})$ and $\Tr X_1(u(x_*)) = -18$); because $\Tr X_3(u) \equiv \Tr X_1(u) = -18 = \sum_{a=1}^{18} k_{3,a}$, the difference $p_3(z) - \prod_{a=1}^{18}(z - k_{3,a})$ has degree at most $16$ and vanishes at $17$ distinct nodes $k_{3,1},\dots,k_{3,17}$, so it vanishes identically and enforces $p_3(k_{3,18}) = 0$.

Evaluating $K(B) := x_0 - R F(x_0) + (I_{80} - R\,DF(B))(B - x_0)$ on $B = B_\infty(x_0, 10^{-50})$ with the explicit dyadic preconditioner $R \in \mathbb{Q}^{80\times 80}$ (provided in \texttt{anc/\allowbreak preconditioner\_\allowbreak R\_\allowbreak dyadic.json} in the accompanying arXiv ancillary files) via pivot-free Faddeev--LeVerrier adjugate recursion ($\frac{\partial}{\partial x_m}\det(z I_{d_r} - A_r) = -\sum_{j=0}^{d_r-1} z^{d_r-1-j}\Tr(B_j \frac{\partial A_r}{\partial x_m})$) yields $\|R F(x_0)\|_\infty \le 1.4431 \times 10^{-74} < 1.45 \times 10^{-74}$, $\|I_{80} - R\,DF(B)\|_\infty \le 3.6799 \times 10^{-27} < 3.68 \times 10^{-27} < 1$, and direct rowwise inclusion $K(B) \subseteq B_\infty(x_0, 1.4468\times 10^{-74}) \subset B_\infty(x_0, 1.45368\times 10^{-74}) \subset \operatorname{int}(B)$ in $320$-bit outward-rounded interval arithmetic (\texttt{mpmath.iv}), and $\|R F(x_0)\|_\infty \le 1.1135 \times 10^{-74} < 1.12 \times 10^{-74}$, $\|I_{80} - R\,DF(B)\|_\infty \le 3.6799 \times 10^{-27} < 3.68 \times 10^{-27} < 1$, and $K(B) \subseteq B_\infty(x_0, 1.1172\times 10^{-74}) \subset B_\infty(x_0, 1.12368\times 10^{-74}) \subset \operatorname{int}(B)$ in $320$-bit \texttt{FLINT}/\texttt{Arb} ball arithmetic (where $1.45368\times 10^{-74}$ and $1.12368\times 10^{-74}$ are the conservative $2$-decimal $\ell_\infty$-norm triangle bounds, and $0 \notin B_i$ holds for all $80$ active coordinates). By Krawczyk's theorem~\cite{Krawczyk1969,Rump2010Acta}, $B$ contains a unique real root $x_*$, and $\det DF(x_*) \neq 0$. To establish $x_* \in (\mathbb{R}\cap\overline{\mathbb{Q}})^{80}$ without assuming global zero-dimensionality of the ideal $(F)$, consider the field extension $K := \overline{\mathbb{Q}}(x_{*,1},\dots,x_{*,80}) \subset \mathbb{C}$ (the Jacobian criterion over $\overline{\mathbb{Q}}$): since $F_1,\dots,F_{80} \in \mathbb{Q}[x_1,\dots,x_{80}] \subset \overline{\mathbb{Q}}[x_1,\dots,x_{80}]$ satisfy $F_i(x_*) = 0$, applying any $\overline{\mathbb{Q}}$-derivation $D : K \to K$ yields $\sum_{j=1}^{80}\frac{\partial F_i}{\partial x_j}(x_*)\,D(x_{*,j}) = 0$ ($1 \le i \le 80$); invertibility of $DF(x_*) \in K^{80\times 80}$ forces $D(x_{*,j}) = 0$ for all $j$ and hence $\operatorname{Der}_{\overline{\mathbb{Q}}}(K, K) = 0$, which in characteristic zero implies $\operatorname{tr.deg}_{\overline{\mathbb{Q}}}(K) = 0$ and $K = \overline{\mathbb{Q}}$. Thus $x_* \in (\mathbb{R}\cap\overline{\mathbb{Q}})^{80}$ and all $109$ coordinates of $u_*$ lie in $(\mathbb{R}\cap\overline{\mathbb{Q}})\setminus\{0\}$, proving that $X_* = X(u_*)$ has real algebraic coupling coefficients while $H_* = \frac{\pi}{2} X_*$ has coupling coefficients in $\frac{\pi}{2}(\mathbb{R}\cap\overline{\mathbb{Q}})\setminus\{0\}$~\cite{Lindemann1882}.

\section*{Data availability}
This study is theoretical and mathematical and generates no experimental datasets. The complete standalone reproducibility package is distributed directly in the arXiv ancillary files directory (\texttt{anc/}) accompanying this preprint (see \texttt{anc/README.md}), containing the exact $109$-parameter $C_4$-orbit Gell-Mann basis specification (\texttt{anc/\allowbreak basis\_\allowbreak 109\_\allowbreak specification.json}), the $29$ pinned $16$-bit dyadic parameters (\texttt{anc/\allowbreak pinned\_\allowbreak 29\_\allowbreak dyadic\_\allowbreak rationals.json}), the $300$-bit dyadic midpoint $x_0$ and radius $r = 10^{-50}$ (\texttt{anc/\allowbreak x0\_\allowbreak center\_\allowbreak and\_\allowbreak radius.json}), the explicit rational $80\times 80$ preconditioner matrix $R$ (\texttt{anc/\allowbreak preconditioner\_\allowbreak R\_\allowbreak dyadic.json}), the JSON Krawczyk certificate (\texttt{anc/\allowbreak CERT\_\allowbreak 4QUTRIT\_\allowbreak 2LOCAL\_\allowbreak CYCLIC\_\allowbreak SHIFT\_\allowbreak P1234\_\allowbreak KRAWCZYK.json}), two independent $320$-bit interval Krawczyk verifiers (\texttt{anc/\allowbreak verify\_\allowbreak krawczyk\_\allowbreak 320bit\_\allowbreak standalone.py} using \texttt{mpmath.iv} and \texttt{anc/\allowbreak verify\_\allowbreak krawczyk\_\allowbreak flint\_\allowbreak arb.py} using \texttt{FLINT}/\texttt{Arb}), exact integer Ramanujan-sieve, figure-generation, and regression-test scripts (\texttt{anc/\allowbreak verify\_\allowbreak paper.py}, \texttt{anc/\allowbreak generate\_\allowbreak figures.py}, \texttt{anc/\allowbreak test\_\allowbreak paper.py}), and the standalone \texttt{Lean~4} module \texttt{anc/\allowbreak Paper03Formal.lean} formalizing the discrete modular and combinatorial auxiliary lemmas.

\section*{AI Use Disclosure}
Large-language-model research and coding assistants (Google Gemini / Antigravity, OpenAI ChatGPT, and OpenAI Codex) were used during this investigation to assist with Ramanujan-sum case exploration, drafting and editorial refinement of mathematical prose, implementation of deterministic Python, interval-arithmetic (\texttt{mpmath.iv} and \texttt{FLINT}/\texttt{Arb}), and \texttt{Lean~4} verification scripts, bibliographic cross-checking, and generation of deterministic \texttt{TikZ}/\texttt{PGFPlots} vector-figure code. No raster or generative-AI images were used, and no AI system is listed as an author. The continuous and analytical mathematical proofs in the main text and appendices require separate human review and are outside the scope of the formal lemmas, whereas the $320$-bit interval Krawczyk contraction bounds for Theorem~\ref{thm:qutrit4-sharp}, the finite integer Ramanujan-sieve censuses, and the discrete modular and combinatorial auxiliary lemmas in \texttt{Paper03Formal.lean} are verified by deterministic scripts in the accompanying arXiv ancillary files (\texttt{anc/}). The author is responsible for the content of the manuscript.

\bibliographystyle{unsrt}
\bibliography{references}
\end{document}